\pdfoutput=1
\documentclass[aps,titlepage,12pt,letterpaper]{revtex4}
\usepackage{amsfonts}
\usepackage{amsmath}
\usepackage{graphicx}
\usepackage{url}
\usepackage[justification=raggedright,font={scriptsize,sf},singlelinecheck=false]{caption}

\usepackage[hidelinks]{hyperref}

\begin{document}

\title{Cultural norms shape how scientists negotiate peer review}

\author{Huihuang Jiang, Xifeng Gu, Haoxian Liu, Ying Fan and An Zeng\footnote{Corresponding author: anzeng@bnu.edu.cn}}
\affiliation{School of System Science, Beijing Normal University, Beijing 100875, China.}

\begin{abstract}
Peer review is the central gatekeeper of modern science, yet whether scientists across cultural environments negotiate criticism under a single universal norm remains unclear. Here we integrate structured reviewer--author exchanges from 45,144 \emph{Nature Communications} articles (2017--2025) with OpenAlex career records, four global cultural value frameworks and neural AI-editing measurements. Holding criticism type and severity constant, we uncover a discipline-wide fault line separating relational accommodation in East Asia from dialectical negotiation in the West: East Asian authors choose full acceptance 8.3 percentage points more often and explicit rebuttal 2.4 percentage points less often than Western peers, yet show no lower conditional persuasion rate when they rebut. Nearly two-thirds of the revision gap originates on the author side, tracks national individualism ($r = -0.89$), intensifies super-additively within shared-origin lead teams at identical Western universities and scales monotonically with East Asian career origin. Among East Asian papers, intensive substantive revision accompanies a compliance dividend of 15.7\% higher three-year citations and 2.3-fold sharper reductions in second-round criticism burden. After ChatGPT emerged, however, AI-edited prose widened East Asian deferential praise without raising substantive revision, pointing to a rhetorical--substantive decoupling and showing that globalized institutions and intelligent tools remain filtered through enduring cultural norms.
\end{abstract}

\maketitle
\section*{Introduction}

Peer review stands at the institutional core of modern science, governing which knowledge claims enter the published record, how manuscripts are revised and how scientific credit is allocated under intensifying editorial and reviewer workload~\cite{zuckerman1971patterns,lee2013bias,aczel2025present}. Over the past two decades, however, the demographic centre of gravity of the global scientific enterprise has shifted dramatically, as research output from East Asia, led by mainland China, South Korea, Japan and Singapore, has expanded to rival North America and Western Europe across major international journals~\cite{fortunato2018science,xie2014china}, accompanied by extensive cross-border researcher mobility~\cite{sugimoto2017scientists} alongside persistent geographic disparities in scientific recognition~\cite{gomez2022leading}. Despite this rapid globalization of scientific participation, large-scale empirical studies of peer review have focused primarily on editorial gatekeeping and acceptance dynamics~\cite{zhang2026editorial}, disparities linked to gender, author prominence, race or geographical representation~\cite{squazzoni2021peer,huber2022nobel,liu2023nonwhite,zumeldumlao2025geographical}, and the effects of open peer review on referee behaviour~\cite{bravo2019effect}, as well as how journal impact factor relates to review thoroughness and helpfulness~\cite{severin2023relationship}.

Much less is known about the interactive core of peer review itself, namely how research teams across different cultural environments negotiate technical criticism, decide what to revise and contest reviewer objections across rounds of revision. Emerging analyses of open peer-review correspondence show that linguistic choices in written author--reviewer exchanges can shape subsequent referee reactions~\cite{sun2024behavioral}. Moreover, our prior issue-level study of \emph{Nature Communications} correspondence developed a fixed-prompt large language model (LLM) pipeline to extract structured reviewer--author comment pairs and showed that demanding peer review (combining stronger criticism with greater revision burden) is associated with higher subsequent citation impact among accepted articles, whereas coarse team attributes explain relatively little overall variation~\cite{jiang2026demanding}. Yet whether researchers embedded in distinct societies adopt systematically different negotiation and revision strategies when confronting identical criticisms, and whether the downstream returns to intensive revision differ across cultures, remain open questions.

Whether scientists across societies respond to peer criticism under a single universal behavioural norm represents a central theoretical tension. On one hand, Mertonian norms of universalism and organized scepticism~\cite{merton1973sociology}, reinforced by English-language international journals, shared methodological standards and global editorial gatekeeping, suggest that researchers confronting equivalent scientific objections in the same venue should converge toward comparable revision and rebuttal strategies regardless of cultural origin, leaving any residual regional disparities attributable primarily to external referee demands or the manifold linguistic costs borne by non-native English researchers~\cite{amano2023manifold}. On the other hand, decades of cross-cultural psychology, cultural evolution and sociology demonstrate that societies differ systematically in how individuals construe the self, navigate authority and express disagreement. In particular, this literature contrasts independent self-construals, analytical debate, weaker conformity and explicit boundary-setting prevalent in Western societies~\cite{markus1991culture,nisbett2001culture,henrich2010weirdest,schulz2019church} against interdependent self-construals and relational harmony~\cite{kitayama2024cultural} alongside stronger hierarchy and tighter behavioural norms prevalent across East Asian societies~\cite{hofstede2001culture,house2004culture,gelfand2011differences,talhelm2020historically}. Because scientific practices are transmitted through academic mentorship and early-career training~\cite{ma2020mentorship}, culturally rooted negotiation styles may endure even inside globalized institutions rather than dissolving under uniform editorial rules.

This tension has acquired immediate urgency following the rapid diffusion of generative LLMs into scientific writing~\cite{kobak2025delving,liang2025quantifying,kusumegi2025scientific} and peer review~\cite{liang2024monitoring,thakkar2026large} since late 2022. Recent large-scale evidence indicates that LLM writing assistants can decouple linguistic polish and complexity from underlying manuscript quality~\cite{kusumegi2025scientific}, shrink stylistic diversity while flattening author identity cues~\cite{sourati2026shrinking}, and exhibit Western-skewed cultural value alignments~\cite{tao2024cultural}. Because generative AI sharply reduces the effort required to produce fluent, polite English rebuttal prose without lowering the laboratory or analytical cost of executing new experiments, it creates a natural test of how intelligent tools interact with scientific norms. Generative AI might operate as a cultural equalizer that homogenizes scholarly communication across regions; alternatively, it could act as an asymmetric cultural amplifier that expands polite deference in language while loosening its link to substantive scientific revision.

Here we address three progressive questions. First, do researchers across regions adopt systematically different response strategies and revision efforts when confronting identical types and severities of peer criticism, and do these differences generalize across scientific disciplines? Second, to what extent do regional gaps reflect external reviewer demands, national institutional structures or English proficiency versus internalized cultural norms shaped by academic socialization and reinforced within shared-origin research leadership? Third, how do divergent negotiation norms relate to second-round review outcomes and post-publication citations, and how is generative AI reshaping the balance between rhetorical deference and substantive revision? To answer these questions, we extend our structured comment--response extraction framework~\cite{jiang2026demanding} across the complete journal-wide OpenAlex bibliometric and career-mobility universe of all 65,474 \emph{Nature Communications} research articles published from 2017 to 2025~\cite{priem2022openalex}, integrating 1,388,993 substantive reviewer--author exchanges from 45,144 peer-reviewed articles, four global cultural frameworks spanning Hofstede~\cite{hofstede2001culture,hofstede2011dimensionalizing}, GLOBE~\cite{house2004culture}, Schwartz~\cite{schwartz2006theory} and the World Values Survey~\cite{inglehart2005modernization,welzel2013freedom}, and neural AI-editing measurements across 48,302 dual-speaker segmented peer-review files covering the entire 2017--2025 span~\cite{thai2026editlens,bao2024fast}.

\section*{Results}

\subsection*{Measuring global peer-review interactions}

Accepting a suggestion to rephrase a sentence and agreeing to conduct an additional control experiment represent the same response strategy, yet entail vastly different scientific effort. To distinguish how researchers negotiate criticism from how much work they report undertaking, we construct a strictly nested 2017--2025 research-article corpus anchored to OpenAlex~\cite{priem2022openalex} (Fig.~1a, Supplementary Table~1 and Methods). Across the complete journal-wide OpenAlex baseline of 65,474 \emph{Nature Communications} research articles, our structured interaction panel covers 45,144 articles processed through a single fixed-prompt LLM pipeline extending our earlier framework~\cite{jiang2026demanding}, yielding 1,388,993 substantive reviewer--author comment exchanges. For each exchange, the pipeline separates reviewer demands (eight criticism categories and 1--10 opinion strength), author response strategy (five mutually exclusive classes) and reported revision effort (1--10 revision cost), alongside observed persuasion outcomes in subsequent rounds (Fig.~1a). Auditing regional composition against the journal-wide baseline in every year from 2017 to 2025 confirms that East Asian institutional share in the structured panel tracks the full journal within $\pm 1.2$ percentage points (pp) in every single year, arguing against major regional representation bias (Supplementary Table~1).

Figure~1b summarizes this global baseline across all 1,388,993 exchanges. Presentation, methodology and analysis or interpretation together account for four-fifths of substantive criticisms, with opinion strength centred near the middle of the scale (mean $4.77$, standard deviation (s.d.) $1.93$) and reported revision cost right-skewed with a secondary peak for major experimental or analytical revisions (mean $3.80$, s.d.~$2.03$). On the response side, authors accept three-quarters (75.0\%) of reviewer comments in full (``Accept \& Revise''), whereas explicit rebuttals account for only 4.1\% of responses (Fig.~1b). Benchmarking our extraction against an independent 50-article corpus coded by five domain researchers confirms that automated coding matches or exceeds human inter-annotator agreement across all five constructs, reaching paper-level Spearman correlations of $\rho = 0.93$ for both opinion strength and revision cost compared with human averages of $0.89$ and $0.87$ (Supplementary Fig.~1 and Supplementary Note~1).

Mapping demographic and career-mobility structure across all 65,474 articles shows why \emph{Nature Communications} offers a rare natural laboratory for studying scientific norms (Fig.~1c--e). Neural name-origin inference (\texttt{n2e})~\cite{hafner2024equal} shows that East Asian names account for 49.5\% of first authors and 41.1\% of last authors (conventionally the senior investigator in experimental disciplines) across the nine-year journal universe, with both-East-Asian lead pairs comprising 37.4\% of articles and mixed pairs 15.8\% (Fig.~1c). Tracing each last author's earliest geolocated OpenAlex affiliation reveals substantial cross-regional circulation, including 2,317 West-affiliated articles led by East-Asia-origin last authors and 4,984 East-Asia-affiliated articles led by West-origin last authors (Fig.~1d). Between 2017 and 2025, annual output nearly tripled from 4,304 to 12,077 articles as East Asian institutional share more than doubled (20.5\% to 43.1\%) and East Asian first-author share climbed from 40.1\% to 58.6\% (Fig.~1e). Over the same period, authors' full-acceptance rate rose from 70.1\% to 75.8\% while explicit rebuttals fell from 5.4\% to 3.5\%. Whether this macro shift reflects systematically different negotiation norms when researchers face identical criticisms is the question we test next.

\subsection*{Global cultural fault line in peer review}

To compare peer-review behaviours globally without privileging any single country as an arbitrary reference, we estimate covariate-adjusted deviations centred on the sample-weighted global mean (set to zero), controlling for primary-field by publication-year fixed effects, author and institutional prestige ($h$-index) and team size (Methods). Figure~2a maps these deviations across all 41 economies with at least 20 articles (44,401 covariate-complete articles, 98.4\% of the structured corpus). Two overlapping patterns emerge immediately. On the reviewer side (Fig.~2a, left), manuscripts from Asian hubs generally attract harsher criticism than the global average, whereas Western economies fall predominantly below zero. On the author side (Fig.~2a, right), the East--West separation becomes razor-sharp. Across the 25 major scientific economies with at least 100 articles (Supplementary Fig.~2), all seven Asian economies lie strictly above the global mean in reported revision cost, whereas all 18 Western economies lie strictly below zero. The distance between the highest Asian hub (South Korea, $+0.342$) and the lowest Western hub (Denmark, $-0.328$) spans $0.67$ points on the 1--10 scale, equivalent to $0.77$ paper-level s.d.

One immediate concern is that this paper-level divide might simply reflect differences in the types or severity of criticisms received. Moving to the comment level across 1,370,147 exchanges in 45,115 regionalized papers, we introduce exact criticism-type by integer-severity by review-round fixed effects alongside field-by-year, prestige and team-size controls, clustering standard errors (s.e.) by article (Methods). Even under identical criticism types and severities, researchers divide symmetrically across the global mean (Fig.~2b and Supplementary Table~2). Both mainland China and other East Asian economies sit well above zero in full acceptance, whereas both the United States and Europe and other Western economies sit symmetrically below it. Pooled across regions, East Asian teams choose Accept \& Revise $+8.31$~pp more often than Western peers (95\% confidence interval (CI) $[8.03, 8.59]$~pp, $P < 10^{-300}$) and Rebut/Disagree $-2.40$~pp less often (95\% CI $[-2.52, -2.29]$~pp, $P < 10^{-300}$). Notably, explicit rebuttal is not the largest non-acceptance divergence; partial acceptance accounts for nearly half of the gap ($-3.91$~pp lower in East Asia), alongside smaller declines in clarification and promises of future work (Fig.~2b). In other words, Western teams differ from East Asian peers not only in contesting points outright, but also in negotiating the scope of revisions. Restricting the sample to pre-ChatGPT (2017--2022) or complete-extraction (2017--2024) years leaves these contrasts virtually unchanged (Supplementary Table~2).

A natural question follows from this asymmetry. Do East Asian authors avoid pushing back because reviewers penalize their rebuttals? The right side of Fig.~2b reveals a striking contrast. Across 56,903 observed explicit rebuttals, conditional persuasion rates cluster tightly around the global mean for all four regions (Fig.~2b and Supplementary Table~2). Comparing East Asia directly against the West yields a small difference indistinguishable from zero ($-0.33$~pp, 95\% CI $[-1.47, 0.81]$~pp, $P = 0.566$). Restricting strictly to rebuttals where the exact same reviewer appears in a subsequent round confirms this null contrast ($+0.42$~pp, $P = 0.555$), and no East Asian disadvantage emerges across 81,181 clarifications either (Supplementary Table~2). Although conditional persuasion is observed only for accepted manuscripts and chosen rebuttals, the data provide no evidence that East Asian pushback is less effective when deployed.

To verify that this East--West divide is neither confined to mild remarks nor driven by disciplinary composition, we examine severity-response curves, a permutation null and field-specific regressions (Fig.~2c--e). At mild criticism severity (level 1), Chinese, other East Asian and Western teams report virtually identical minimal effort; as criticism intensifies toward severe objections (levels 8--9), however, East Asian teams pull steadily ahead of Western peers (Fig.~2c). In a 1,000-iteration paper-level permutation null (Fig.~2c, inset), East Asian ($+0.279$) and Western ($-0.142$) revision costs sit far on opposite sides of the zero-centred null distribution (empirical $P < 0.001$; normal-approximation direct contrast $Z = +48.6$). Estimating the comment-level model separately across the nine largest OpenAlex fields confirms consistent regional divergence across disciplines (Fig.~2d,e). In all nine disciplines, East Asian teams sit above the global mean and Western teams below it, choosing full acceptance 6 to 9~pp more often and explicit rebuttal 2 to 3~pp less often than Western peers, and replacing broad fields with 217 narrow subfield fixed effects leaves the regional gap intact (Supplementary Table~2). Altogether, global peer review splits along a pervasive fault line separating relational accommodation in East Asia from dialectical negotiation in the West, raising the question of what sustains it.

\subsection*{Cultural norms, team synergy and socialization}

Why do scientists working inside the same journal under identical editorial standards negotiate criticism so differently? At the macro level, Fig.~3a tests societal cultural orientation against official English-language status across the 25 major scientific economies ($n = 43,636$ articles). Hofstede's national individualism index (IDV)~\cite{hofstede2001culture,hofstede2011dimensionalizing} exhibits a steep negative correlation with covariate-adjusted revision cost (two-sided Pearson $r = -0.890$, 95\% CI $[-0.951, -0.762]$, $P = 2.7 \times 10^{-9}$), accounting for nearly four-fifths of the cross-national variance. By contrast, official English status shows no significant association ($r = +0.156$, $P = 0.455$; Fig.~3a, inset), as English-official Asian hubs such as Singapore, Hong Kong and India cluster tightly with mainland China and South Korea rather than with the United States or the United Kingdom. Across Hofstede's six dimensions, a single relational--individualistic principal component accounts for 80.1\% of cultural explanatory power (Supplementary Figs.~3 and 4). Cross-framework triangulation against GLOBE societal in-group collectivism~\cite{house2004culture}, Schwartz value axes~\cite{schwartz2006theory} and the 2023 World Values Survey/European Values Study~\cite{haerpfer2024wvs,evswvs2024joint} reproduces the same alignment across all 36 cells of a sensitivity grid spanning alternative estimators and behavioural outcomes ($|r| \ge 0.590$, all $P < 0.0025$; Supplementary Fig.~5 and Supplementary Table~3).

Cross-national correlations alone, however, cannot determine how much of East Asia's greater revision effort simply reflects harsher external reviews. Figure~3b therefore partitions the baseline East Asia--West comment-level revision-cost gap ($+0.360$ points across 1,340,556 comments) into observable reviewer demands versus author-side behaviour. Controlling first for observable reviewer supply (criticism type, integer severity and review round) accounts for one-quarter of the gap (24.9\%), leaving three-quarters (75.1\%) split almost evenly between discrete response-strategy choice (38.2\%) and deeper reported effort even within identical criticism types, severities and acceptance decisions (36.9\%; Fig.~3b). Because sequential entry depends on variable order, an order-invariant Shapley--Owen attribution confirms the same takeaway, placing nearly two-thirds (63.5\%) of the gap on the author side (Supplementary Note~2 and Supplementary Table~3). Although the within-strategy residual may still include unobserved manuscript or review nuances alongside author norms, these results indicate that observable reviewer harshness is not the primary driver.

To separate national institutions, funding regimes and country-level stereotypes from internalized norms, we restrict attention to 26,734 papers published strictly inside 628 Western universities and research institutes and introduce institution, narrow subfield and year fixed effects (Fig.~3c). Within the exact same Western institutions, teams in which only the first author carries an East Asian name ($+0.063$) or only the last author carries an East Asian name ($+0.036$) deviate only modestly from non-East-Asian teams. When both lead authors carry East Asian names, however, reported revision cost jumps to $+0.249$ points ($P = 1.1 \times 10^{-35}$), producing a strong super-additive synergy of $+0.150$ points (95\% CI $[0.086, 0.214]$, institution-clustered $P = 5.4 \times 10^{-6}$; Fig.~3c). In other words, 60.3\% of the same-institution diaspora gap arises from co-lead reinforcement rather than the additive presence of either individual alone. This synergy replicates at the comment level with exact severity controls and when both co-leads share the exact same Western university. Moreover, higher last-author prestige ($h$-index) strengthens rather than attenuates East Asian revision effort ($P = 1.6 \times 10^{-6}$), and within-author fixed effects across 4,075 repeat non-East-Asian Western last authors show that the exact same Western laboratory increases Accept \& Revise by $+1.92$~pp ($P = 0.001$) when collaborating with an East Asian rather than a non-East-Asian first author, weighing against low-status vulnerability or laboratory self-selection (Supplementary Table~4).

To distinguish static name background from academic socialization, we next leverage OpenAlex career histories across 23,005 Western-institution articles, controlling for criticism severity and institution fixed effects (Fig.~3d and Supplementary Note~2). Holding both East Asian names and the same Western universities constant, negotiation strategies scale monotonically with early academic environment. Relative to non-East-Asian peers at the same universities, full acceptance among both-East-Asian-name teams rises from $+3.46$~pp when both co-leads began publishing in the West to $+5.77$~pp when both began in East Asia, with mixed-origin pairs falling in between and explicit rebuttals exhibiting the mirror downward gradient (Fig.~3d). A parallel gradient appears among mixed-name Western teams and persists under strict pre-publication origin timing requiring each author's earliest affiliation to occur within two years of career start (Supplementary Table~4). Taken together, these four layers of evidence suggest that peer-review norms are neither reducible to referee harshness nor static personal traits, reflecting culturally rooted practices shaped by academic socialization and mutually reinforced within shared-origin leadership. This raises a deeper question of why two divergent equilibria have persisted side by side in global science.

\subsection*{The compliance dividend in review and citations}

If East Asian teams routinely expend greater revision effort without facing lower rebuttal success, does relational accommodation represent an uncompensated burden, or does it accompany tangible downstream benefits? Using complete, right-censoring-free OpenAlex citation cohorts (Methods), Fig.~4a reveals a sharp regional asymmetry that we term the ``compliance dividend''. Controlling for criticism severity, author and institutional prestige, team size and field-by-year fixed effects across 26,168 three-year citation records (2017--2023), East Asian articles in the highest revision-cost quartile (Q4) achieve a $+15.7$\% geometric mean citation premium relative to Q1 (95\% CI $[+8.2\%, +23.8\%]$, $P = 1.9 \times 10^{-5}$), nearly three times the $+5.6$\% gain in the West (continuous regional interaction $P = 0.001$). A similar regional divergence persists over the complete five-year window (2017--2021, $+13.3$\% in East Asia versus a flat $+1.8$\% in the West; Supplementary Table~5). For upper-tail impact, defined as field-by-year top-10\% cited papers (Fig.~4a, inset), raw East Asian shares rise from 10.4\% to 14.2\% compared with 8.9\% to 10.3\% in the West, but the fully adjusted regional interaction is borderline positive ($+0.85$~pp per s.d., 95\% CI $[-0.02, 1.72]$~pp, $P = 0.056$). Regional divergence is therefore established more firmly for mean citation impact than for top-decile hit rates (Supplementary Note~3 and Supplementary Table~5).

To trace how demanding review translates into later impact, Fig.~4b compares upstream criticism severity (mean opinion strength) and downstream accepted substantive criticisms (the six scientific categories excluding presentation edits and reference requests) in separate controlled models so that downstream author responses do not absorb upstream reviewer effects. At the upstream reviewer stage, higher opinion strength predicts comparable three-year citation gains in East Asia ($+2.02$\% per $+1$ s.d., $P = 0.029$) and the West ($+2.18$\%, $P = 7.4 \times 10^{-5}$), mirroring our earlier journal-wide finding~\cite{jiang2026demanding}. Moving downstream to substantive author execution, however, regional returns diverge sharply: each $+1$ s.d. increase in accepted substantive criticisms predicts $+4.60$\% higher three-year citations ($P = 1.0 \times 10^{-7}$) and $+1.23$~pp higher field-by-year top-10\% hit probability ($P = 0.002$) in East Asia, nearly double the corresponding Western gains ($+2.48$\% and $+0.63$~pp). By contrast, non-substantive presentation or reference revisions yield zero or negative returns in both regions, and simultaneously controlling both predictors leaves the East Asian substantive advantage intact (Supplementary Table~5). Thus, the regional citation divergence emerges specifically when East Asian teams convert demanding criticism into substantive scientific refinement rather than superficial editorial compliance.

Does intensive first-round revision also pay off immediately inside peer review, before publication? Holding first-round severity, comment count, prestige and field-by-year fixed effects constant across 2017--2025, Fig.~4c examines second-round reviewer reactions in strictly three-round manuscripts ($n = 10,849$), where Round~2 is non-terminal and free of final-acceptance ceiling effects. Moving across first-round revision-cost quartiles reduces total Round-2 criticism burden by $-8.27$ points in East Asia ($47.9$ to $39.6$, $P = 4.3 \times 10^{-7}$), 2.3 times the $-3.58$ reduction in the West (difference-in-differences $P = 0.013$). Unconditional models across all 41,141 multi-round articles confirm steeper East Asian declines in total Round-2 burden and comment counts alongside higher clean Round-2 acceptance and lower risk of reaching three or more rounds (Fig.~4c, inset; all $P < 0.008$). Crucially, conditional on criticisms remaining in Round~2, mean severity per remaining comment shows no regional difference ($P = 0.737$; Supplementary Table~5). In other words, thorough first-round revision lowers Round-2 burden specifically through fewer second-round criticisms rather than softer severity per remaining criticism.

Turning to discrete response strategies, Fig.~4d compares how each normalized strategy share relates to three-year citations. In East Asia, strategy choice separates sharply: each $+1$ s.d. increase in Accept \& Revise accompanies $+7.7$\% higher three-year citations (95\% CI $[+5.5\%, +10.0\%]$, $P = 2.3 \times 10^{-12}$), whereas Partially Accept ($-7.5$\%) and Promise for Future Work ($-5.3$\%) carry steep negative associations, and Clarify and Rebut/Disagree are indistinguishable from zero. Western strategy slopes are four- to fivefold flatter (Accept \& Revise $+1.3$\%, Partially Accept $-1.8$\%; regional interactions $P < 10^{-6}$). Because strategy shares sum to unity, a joint compositional substitution model confirms that shifting responses directly from partial to full acceptance yields substantial, consistent citation gains across both mainland China and other East Asian economies, far exceeding the modest Western gain (Supplementary Note~3 and Supplementary Table~5). Together, these process and impact associations clarify why relational accommodation persists, as thorough substantive revision for East Asian manuscripts facing heightened scrutiny pairs closely with lower second-round criticism volume and higher post-publication impact, whereas Western teams attain comparable impact through more selective negotiation.

\subsection*{Generative AI and rhetorical--substantive decoupling}

Just as response strategy can diverge from revision effort, the rapid diffusion of generative LLMs since late 2022~\cite{liang2024monitoring,kobak2025delving,liang2025quantifying} makes it possible for polite rhetoric to diverge from substantive revision. When intelligent tools collapse the cost of producing fluent, appreciative English prose without lowering the laboratory cost of running new experiments, do cross-cultural differences narrow across regions, or do rhetoric and substance move along different tracks? Dual-speaker segmentation of publicly available 2017--2025 research-article peer-review PDFs isolates pure author-written rebuttal prose across 48,302 clean articles (Methods and Supplementary Note~4). Using supervised EditLens Llama-3.2-3B~\cite{thai2026editlens} as our primary measure of AI-editing extent, Fig.~5a shows that all four core regions tracked an identical, flat human baseline across the six-year pre-ChatGPT era (2017--2022, median $0.034$). Immediately after 2023, trajectories diverge sharply. By 2025, mean AI-editing scores roughly doubled in Europe ($0.086$) and the United States ($0.098$) but more than tripled in mainland China ($0.132$) and other East Asian economies ($0.140$; event-study gains versus the US, both $P < 10^{-33}$), a pattern replicated by EditLens RoBERTa-large and unsupervised Fast-DetectGPT~\cite{bao2024fast} (Supplementary Fig.~6a,b and Supplementary Table~6).

One natural alternative explanation is that East Asian researchers in non-English-speaking countries rely more heavily on AI for translation. To separate cultural norms from national linguistic environment, Fig.~5b estimates post-2023 difference-in-differences (2024--2025 versus 2017--2022) strictly within 607 Western universities ($n = 24,615$ articles, with institution and field fixed effects). Even inside the exact same Western institutions, both-East-Asian-name teams surge by $+0.0354$ (95\% CI $[0.0304, 0.0403]$, institution-clustered $P = 1.7 \times 10^{-44}$) relative to non-East-Asian peers, exceeding the domestic China benchmark ($+0.024$). First-EA-only ($+0.0159$) and last-author-EA-only ($+0.0113$) shifts are markedly smaller, yielding a borderline positive synergy contrast ($+0.0082$, $P = 0.065$; Supplementary Table~6) that echoes Fig.~3c. Across all nine major OpenAlex disciplines in 2025, East Asian authors exceed Western peers on both EditLens (Fig.~5b, inset) and Fast-DetectGPT (Supplementary Fig.~6d).

We next ask whether rising AI editing homogenizes rebuttal tone or selectively amplifies polite deference. Measuring formulaic deferential praise per 1,000 pure author words (Methods), Fig.~5c reveals that East Asian authors express greater deference at every level of AI editing in 2024--2025 and diverge more steeply as AI editing increases (East Asia $\times$ standardized EditLens $= +0.145$ s.d., 95\% CI $[0.108, 0.181]$, $P = 1.1 \times 10^{-14}$). By 2025, mainland Chinese authors average $1.27$ praise expressions per 1,000 words, 3.5 times the US rate and 4.1 times the European rate. Two falsification tests argue against mechanical leakage between AI detectors and polite phrasing (Supplementary Note~4 and Supplementary Table~7). Across the six pre-ChatGPT years when all prose was human-written, this regional interaction vanishes across all three detectors (all $P > 0.21$), whereas measuring AI editing and praise in strictly non-overlapping opening versus body segments of 2024--2025 rebuttals reproduces significant East Asian amplification across every detector--segment pair (all $P < 2 \times 10^{-7}$).

Finally, Fig.~5d contrasts how AI editing relates to rhetorical expression versus substantive revision across standardized 2024--2025 metrics (per $+1$ s.d. of EditLens, controlling for field, year, prestige and criticism severity). The central pattern is a sharp divergence between tone and action. In the rhetorical tier, higher AI editing expands deferential praise far more steeply in East Asia ($+0.396$ s.d.) than in the West ($+0.255$ s.d.), while lengthening rebuttals in both regions. In the substantive tier, however, this polite expansion fails to lift reported scientific work in East Asia. Under EditLens Llama-3.2-3B, higher AI editing accompanies slightly \emph{lower} East Asian revision cost ($-0.034$ s.d.) and Accept \& Revise share ($-0.022$ s.d.) versus modest positive shifts in the West ($+0.042$ and $+0.080$ s.d.; regional interactions $P < 3 \times 10^{-6}$), while leaving East Asian rebuttal and persuasion rates unchanged. Cross-detector comparisons clarify the evidentiary boundary cleanly (Supplementary Fig.~6c,d and Supplementary Table~7). All three detectors confirm stronger East Asian amplification of deferential praise, whereas the negative substantive interaction appears in both supervised EditLens backbones and attenuates to null under unsupervised Fast-DetectGPT ($P = 0.168$ and $P = 0.111$). Altogether, generative AI neither homogenizes cross-cultural negotiation styles nor elevates substantive revision effort in East Asia; instead, AI editing widens cultural gaps in polite deference while diverging from substantive scientific work, marking a rhetorical--substantive decoupling in post-2023 peer review.

\section*{Discussion}

Modern science is widely understood as a global institution bound together by shared epistemological standards and organized scepticism~\cite{merton1973sociology}. Integrating nearly 1.4 million reviewer--author exchanges, journal-wide career-mobility records, four global cultural value frameworks and post-ChatGPT neural text analyses across 2017--2025, our findings reveal a fundamental asymmetry in how that institution operates in practice. Although international journals enforce uniform editorial procedures, the micro-level norms through which scientists negotiate criticism remain sharply differentiated along cultural lines. Across every major scientific discipline examined, global peer review splits into two persistent behavioural styles---relational accommodation in East Asia, characterized by full acceptance, extensive reported revision and restrained explicit rebuttal, and dialectical negotiation in the West, characterized by more frequent partial acceptance, scope negotiation and open disagreement.

Viewed through the competing hypotheses laid out at the outset, our multi-level evidence narrows the range of plausible mechanisms considerably. Accounts attributing regional divergence solely to harsher external refereeing, disciplinary specialization or national English-language barriers do not explain the core empirical pattern. Nearly two-thirds of the East Asia--West revision gap persists beyond observable reviewer demands, English-official Asian research hubs such as Singapore, Hong Kong and India cluster closely with mainland China and South Korea rather than with the United States or the United Kingdom, and substantial gaps re-emerge among researchers working inside the exact same Western universities. At the same time, the strong super-additive reinforcement observed when both lead authors carry East Asian names---combined with the monotonic socialization gradient across early career-affiliation regions and the behavioural shift observed within identical Western laboratories collaborating with East Asian versus non-East-Asian first authors---indicates that these norms operate as socially transmitted, relationally activated practices rather than static individual traits. Consistent with broader evidence on homophily and cross-background collaboration in science~\cite{freeman2015collaborating,alshebli2018preeminence}, shared leadership across cultural backgrounds moves revision practices toward local institutional norms, whereas same-origin leadership sustains high accommodation even among highly prestigious investigators.

Equally important, extending our earlier finding that demanding peer review accompanies higher post-publication impact~\cite{jiang2026demanding}, the compliance dividend helps clarify why two distinct peer-review equilibria coexist across generations rather than converging on a single strategy. East Asian manuscripts face more severe initial criticism on average, yet thorough substantive acceptance is closely paired with faster resolution of unresolved objections in subsequent rounds and higher three- and five-year citation impact, driven specifically by deep engagement with scientific criticisms rather than cosmetic presentation edits. Western teams, by contrast, achieve comparable citation impact through more selective partial acceptance and negotiation without incurring the same revision burden. Notably, when East Asian authors do choose to rebut or clarify an objection, their conditional resolution rate shows no disadvantage relative to Western peers, reinforcing the interpretation that restrained pushback reflects internalized norms and equilibrium revision incentives rather than uniform futility in persuading referees.

Our post-2023 findings also clarify how generative AI is reshaping peer review~\cite{liang2024monitoring} and carry concrete implications for journal editors and research institutions. Whereas recent word-frequency analyses report a sharp rise in AI-generated or substantially modified text among anonymous reviewers alongside minimal detectable shifts in author rebuttals~\cite{dong2026asymmetric}, our edit-intensity and conditional-curvature detectors reveal substantial, culturally divergent AI editing on the author side. One plausible explanation is that named authors facing editorial scrutiny carefully avoid overt AI signature words while still relying on LLMs for local polishing, discourse organization and courteous framing. Contrary to the expectation that writing assistants will homogenize scholarly communication across cultures, this selective AI editing is linked to wider cultural gaps in polite deference without commensurate gains in substantive revision, marking a rhetorical--substantive decoupling. When the cost of producing appreciative prose collapses while the cost of running additional experiments or re-analysing data remains unchanged, surface-level compliance expands most rapidly where cultural norms already favour deference, without raising (and in supervised edit-intensity models slightly reducing) the substantive effort that historically supported the compliance dividend. For editors and referees, this decoupling underscores the value of anchoring review checklists and decision letters to concrete analytical and experimental verification rather than the length or tone of author rebuttals. For doctoral training programmes and laboratory leaders, recognizing that dialectical pushback and thorough accommodation represent complementary strengths, and that cross-cultural co-authorship bridges the two, points toward mentorship that equips early-career scientists both to execute rigorous revisions and to articulate principled disagreement when reviewer demands are unwarranted.

While this study establishes an empirical basis for understanding cultural norms in peer review, several limitations warrant careful consideration when interpreting our results. First, our analyses rely on observational peer-review records and post-2023 temporal comparisons rather than randomized assignments; accordingly, the observed citation and second-round process returns represent covariate-adjusted conditional associations and do not establish unconditional causal effects of compliance. Second, because \emph{Nature Communications} publishes peer-review histories only for accepted manuscripts, we cannot observe rejected submissions or editorial desk rejections. Selection into acceptance could partly influence conditional persuasion or citation patterns if manuscripts with unrecorded intense disputes face different rejection risks across regions; conversely, restricting attention to a single highly selective international journal where authors already self-select into globalized standards may actually underestimate the full extent of cultural differentiation across the broader scientific publishing ecosystem. Third, neural name-origin inferences, earliest recorded publication countries and automated AI-editing scores remain imperfect proxies for self-reported cultural background, formal doctoral training and actual LLM prompting behaviour, and reported revision cost captures stated author work rather than audited laboratory time. Extending this framework to venues that archive rejected submissions, pairing rebuttal text directly with manuscript version histories and tracking how referees adapt to increasingly AI-polished exchanges represent promising directions for understanding how cultural norms and generative technologies co-evolve across modern science.

\section*{Methods}

\subsection*{Data sources and unified sample construction}

Our empirical analysis uses a strictly nested 2017--2025 architecture anchored to a single bibliometric backbone, OpenAlex~\cite{priem2022openalex}, restricted uniformly across every layer to research articles (\texttt{work\_type == "article"}) and linked by DOI to publicly posted \emph{Nature Communications} peer-review files (Supplementary Table~1). First, at the journal-wide layer (L0; Fig.~1c--e), we retrieved all 65,474 \emph{Nature Communications} research articles published between 2017 and 2025 together with 100\% of their disambiguated first- and last-author profiles (97,784 unique lead authors), 3,059 last-author institutions, annual citation trajectories, 26 OpenAlex primary fields (\texttt{topic\_field}), 222 narrow subfields (\texttt{topic\_subfield}) and 97 countries or territories.

Second, strictly within L0, for the full-corpus AI analysis across 2017--2025 (L1; Fig.~5), we scanned all 50,434 publicly available \emph{Nature Communications} research-article open peer-review PDFs published from 2017 to 2025. After layout-aware dual-speaker text segmentation requiring at least 100 pure words on both the reviewer and author sides, 48,302 articles (95.8\% sample retention) entered full-corpus neural AI scoring; linking to verified OpenAlex publication years yields 48,271 regionalized articles overall (91 economies) and 47,242 articles in the four core regions (Fig.~5a).

Third, also strictly nested within L0, our primary structured interaction panel (L2; Fig.~1a,b, Fig.~2, Fig.~3, Fig.~4c and Fig.~5d) comprises all 45,144 research articles published between 2017 and 2025 whose peer-review files completed single-model GPT-5.5 extraction (1,388,993 substantive comment--response exchanges across review rounds; 41,191 disambiguated first authors and 31,738 last authors, or 71,766 unique lead authors; 2,632 last-author institutions; 26 fields and 217 subfields; 44,442 overlapping L1). Of these 45,144 articles, 45,115 (99.94\%) carry verified last-author country assignments spanning 88 economies; 41 economies have at least 20 articles (44,401 covariate-complete articles for global-mean mapping in Fig.~2a, representing 98.4\% of the corpus), and 25 major scientific economies have at least 100 articles (43,636 covariate-complete articles). OpenAI retired GPT-5.5 before the remaining 2,856 available 2025 article PDFs could be processed; rather than mixing an incompatible LLM for a single year, we retain the 73.2\% single-model 2025 coverage ($n = 8,843$ articles), verify zero regional representation bias against the complete journal-wide OpenAlex baseline in every year from 2017 to 2025 (Supplementary Table~1) and confirm full invariance in pre-ChatGPT (2017--2022) and complete-year (2017--2024) subsamples (Supplementary Table~2). Paper-level structured metrics were aggregated with equal weighting across comments.

Fourth, strictly nested within L2, complete right-censoring-free citation cohorts in OpenAlex cover three-year citations (L3: $C_3$, publication years 2017--2023; 27,054 articles overall, yielding 26,168 East Asian or Western articles with complete covariates for Fig.~4a,b,d) and five-year citations ($C_5$, publication years 2017--2021; 15,739 overall, yielding 15,239 East Asian or Western articles; Supplementary Table~5).

\subsection*{Structured peer-review extraction and validation}

Building on our previously established issue-level peer-review extraction framework~\cite{jiang2026demanding}, each peer-review PDF in the 2017--2025 structured corpus was parsed into comment--response items using a fixed-prompt GPT-5.5 extraction pipeline. For every substantive comment raised by a reviewer in a given review round, the extractor records the criticism category (Presentation, Methodology, Analysis/Interpretation, Logic, Scope, Novelty/Contribution, Conceptual or Recommend Reference), integer opinion strength ($1$--$10$), author response strategy (Accept \& Revise, Partially Accept, Clarify Misunderstanding, Rebut/Disagree or Promise for Future Work), integer revision cost ($1$--$10$) reflecting reported work undertaken or committed, and binary persuasion outcome ($1$ if the reviewer explicitly accepted the response, did not re-raise the objection in a subsequent round or no subsequent round occurred, and $0$ if the objection was re-raised; Supplementary Note~1).

Measurement validity was established on an independent human-coded benchmark of 50 articles annotated by five trained domain researchers (Supplementary Fig.~1 and Supplementary Note~1). Agreement was evaluated using leave-one-out comparisons, benchmarking each human annotator against the consensus of the remaining four annotators and comparing the model against the exact same four-annotator consensus. At the comment level, model performance matches or exceeds the human benchmark across all five metrics: comment segmentation ($F_1 = 0.889$ versus human mean $0.886$, range $[0.880, 0.898]$), opinion type ($\kappa = 0.765$ versus $0.786$ $[0.733, 0.827]$), response strategy ($\kappa = 0.644$ versus $0.630$ $[0.587, 0.675]$), opinion strength (Spearman $\rho = 0.935$ versus $0.928$ $[0.921, 0.935]$) and revision cost ($\rho = 0.840$ versus $0.837$ $[0.786, 0.902]$; Supplementary Fig.~1a). At the paper level, the extraction outperforms human inter-annotator agreement on opinion strength ($\rho = 0.930$ versus $0.891$), revision cost ($\rho = 0.929$ versus $0.865$) and rebuttal rate ($\rho = 0.695$ versus $0.634$; Supplementary Fig.~1b). Independent GPT-5.5 re-runs on aligned comments exceed all ten human annotator pairs in repeatability across every construct ($\kappa = 0.813$ and $0.738$; $\rho = 0.936$ and $0.871$; Supplementary Fig.~1c). Per-class consensus $F_1$ reaches $0.957$ for Accept \& Revise and $0.878$ for Rebut/Disagree (Supplementary Fig.~1d), and cross-fitted lexical validation confirms that both opinion strength and revision cost track identical high-score vocabulary shares for model and human ratings (Supplementary Fig.~1e,f).

\subsection*{Regional grouping, name classification and career origin}

Each article is assigned to its last author's (conventionally the senior investigator or principal investigator (PI) in experimental disciplines) primary institutional country in OpenAlex and grouped into five macro regions across the structured 2017--2025 panel: United States ($n = 12,556$), Europe and other Western countries ($n = 16,603$, comprising Western Europe, Canada, Australia, New Zealand and Israel), mainland China ($n = 10,761$), other East Asia ($n = 4,256$, comprising Japan, South Korea, Singapore, Hong Kong and Taiwan) and Other ($n = 939$, comprising Eastern Europe, Russia, Latin America, the Middle East, Africa and South Asia). Pooled East Asia versus West contrasts compare mainland China plus other East Asia ($n = 15,017$) against the United States plus Europe and other Western countries ($n = 29,159$).

To distinguish geographic institutions from cultural background within the same Western universities (Figs.~1c, 3c,d and 5b), we classified all 93,418 unique OpenAlex first- and last-author display names in the L0 research-article universe using the peer-reviewed, fairness-calibrated \texttt{n2e} neural name-origin classifier (eight-group model: East Asian, European, Celtic, Hispanic, South Asian, Nordic, Muslim and African)~\cite{hafner2024equal}. Because name-based inference is an imperfect proxy rather than self-reported ethnicity, nationality or native language, we label these categories strictly as inferred name-origin groups and verify robustness against an alternative 299-surname dictionary (Supplementary Note~2). Academic career origin (Figs.~1d and 3d) was operationalized across all 97,784 disambiguated OpenAlex lead authors in the L0 research-article universe (97,746 with geolocated institutional histories, 99.96\%) by identifying the country of each author's earliest geolocated institutional affiliation recorded in OpenAlex, with sensitivity checks restricting strictly to affiliations observed within two years of career start and prior to the focal publication year (Supplementary Table~4).

\subsection*{Cross-national cultural frameworks and decomposition}

To test whether macro-level peer-review differences track societal cultural orientations (Fig.~3a and Supplementary Figs.~3--5), we merged our 25-economy covariate-adjusted revision-cost estimates ($n \ge 100$ papers per economy) with four global cross-cultural datasets: Hofstede's six national dimensions (IDV, PDI, IVR, LTO, MAS and UAI; $N = 25$, $N = 24$ for IVR)~\cite{hofstede2001culture,hofstede2011dimensionalizing}, GLOBE Phase~2 societal cultural practices (``as is'', nine dimensions; $N = 23$)~\cite{house2004culture}, Schwartz's seven cultural value orientations and two bipolar axes ($N = 24$)~\cite{schwartz2006theory}, and the 2023 World Values Survey/European Values Study cultural map (self-expression versus survival, secular-rational versus traditional and Welzel emancipative values; $N = 25$, plus Wave~7 only, $N = 22$)~\cite{inglehart2005modernization,welzel2013freedom,haerpfer2024wvs,evswvs2024joint}. Although Hofstede's core IDV index derives from IBM employee surveys independent of the World Values Survey, his sixth dimension (IVR) and revised LTO draw in part on World Values Survey items~\cite{hofstede2011dimensionalizing}, whereas GLOBE and Schwartz represent separate survey instruments. Official English status was coded as an indicator for Australia, Canada, Hong Kong, India, Singapore, the United Kingdom and the United States. Principal component analysis was performed on standardized Hofstede scores across the 24 economies with complete six-dimension profiles (Supplementary Fig.~4).

To partition the East Asia--West revision-cost gap ($n = 1,340,556$ comments) into observable reviewer-side demands versus author-side behaviour (Fig.~3b), we compared four nested comment-level linear regressions: baseline controls ($\text{S1}$: field-by-year fixed effects, author and institutional $\log(1 + h)$, $\log(\text{team size})$), adding observable reviewer supply ($\text{S2}$: criticism-type by integer-severity fixed effects and review-round fixed effects), adding author response strategy ($\text{S2}'$: five response-strategy indicators) and including both ($\text{S3}$). To eliminate ordering dependence, we calculated the exact two-block Shapley--Owen attribution by averaging each block's marginal gap reduction across both entry orders (Supplementary Note~2 and Supplementary Table~3).

\subsection*{Econometric specifications and permutation null model}

Global-mean-centred estimates in Fig.~2a,b,d,e were estimated via weighted sum-to-zero linear contrasts derived from a single ordinary least squares (OLS) regression with exhaustive regional or country indicators and fixed effects. Specifically, for regional indicators $g \in \{1, \dots, G\}$ with sample weights $w_g = n_g / \sum_{k=1}^{G} n_k$, each group's deviation from the sample-weighted global mean is $\delta_g = \beta_g - \sum_{k=1}^{G} w_k \beta_k$, with exact standard errors computed from the full cluster-robust variance--covariance matrix $\mathbf{V}$ as $\text{s.e.}(\delta_g) = \sqrt{\mathbf{c}_g^{\top} \mathbf{V} \mathbf{c}_g}$, where $\mathbf{c}_g$ is the linear contrast vector. Paper-level regressions (Fig.~2a, Fig.~3a,d and Fig.~4) use heteroskedasticity-robust (HC1) or institution-clustered standard errors; comment-level regressions (Fig.~2b,d,e and Fig.~3b,c) cluster standard errors at the article level.

For the permutation null in Fig.~2c ($n = 1,384,780$ comments across 45,112 regionalized articles with integer severity 1--9), we computed paper-level bootstrap distributions (1,000 iterations) of East Asian and Western revision cost relative to the global mean alongside 1,000 paper-level permutations randomly reassigning regional labels across articles. Standardizing each group's observed deviation by its own-size permutation null s.d. yields symmetric $Z$-scores ($Z_{\text{EA}} = +48.6$, $Z_{\text{West}} = -47.1$, direct contrast $Z = +48.6$).

For within-institution team synergy (Fig.~3c), we estimated a single regression over 26,734 papers in 628 Western institutions (minimum five papers per institution, excluding dual West--East Asia affiliated last authors) containing institution, narrow OpenAlex subfield and year fixed effects, prestige and team-size controls, and mutually exclusive indicators for First-EA-only ($\beta_F$), Last-EA-only ($\beta_L$; labelled PI EA only in Fig.~3c) and Both-EA ($\beta_B$) relative to Neither-EA teams. Super-additive synergy was evaluated directly from the same model's institution-clustered variance--covariance matrix as $\Delta_{\text{syn}} = \beta_B - \beta_F - \beta_L$.

For citation returns (Fig.~4a,b,d), we restricted to complete OpenAlex three-year (2017--2023, $n = 26,168$) and five-year (2017--2021, $n = 15,239$) cohorts, modelling $\log(1 + C_3)$ and the strict field-by-year top-10\% citation indicator ($\ge 90$th percentile of $C_3$ within each primary field and publication year) as functions of revision-cost quartiles or standardized continuous scores, controlling for opinion strength, author and institutional prestige, team size and field-by-year fixed effects. Percentage citation changes are reported as exact geometric mean ratios $\exp(b) - 1$. In Fig.~4d, each normalized response-strategy share was evaluated per $+1$ s.d. individually, and complemented by a joint compositional substitution model entering four strategy shares simultaneously (omitting Partially Accept as reference, scaled per $+10$~pp substitution; Supplementary Table~5 and Supplementary Note~3). Round-2 burden models (Fig.~4c) control for Round-1 total and mean severity, Round-1 comment count, prestige and field-by-year fixed effects, and are estimated across the full 2017--2025 corpus both unconditionally in all multi-round articles ($n = 41,141$) and in strictly three-round articles ($n = 10,849$). All hypothesis tests are two-sided.

\subsection*{Dual-speaker PDF segmentation and neural AI detection}

To score pure author-written rebuttal prose across the full 2017--2025 window without contamination from reviewer reports or journal templates, we implemented a layout-aware dual-speaker parser (Supplementary Note~4). For each of the 50,434 publicly available research-article PDFs, the parser identifies Springer Nature SNAPP versus classic manuscript-tracking layouts using embedded font fingerprints and speaker boundaries, removes journal boilerplate and strips verbatim quoted reviewer passages from author rebuttal pages via 6-gram shingle overlap against that same paper's cleaned reviewer text, retaining 48,302 articles (95.8\%) with at least 100 pure words per side.

Cleaned author texts were scored in \texttt{bfloat16} precision across three complementary neural detectors: (1) EditLens Llama-3.2-3B~\cite{thai2026editlens} (merged LoRA with 4-class ordinal head over 1,024-token windows, computing expected editing intensity $\sum_{k=0}^{3} k \, p_k / 3 \in [0, 1]$, where $p_k$ is the predicted probability of ordinal bucket $k$), (2) EditLens RoBERTa-large (512-token windows) and (3) unsupervised Fast-DetectGPT~\cite{bao2024fast}, which computes analytic conditional probability curvature over original-cased 480-token windows using Llama-3.2-3B as the sampling reference model and Llama-3.2-3B-Instruct as the scoring model. Ultra-long rebuttal letters were covered via uniformly spaced chunks from opening to conclusion, storing opening-chunk and technical-body scores separately for cross-segment leakage tests.

Deferential praise density (Fig.~5c,d) was measured as occurrences per 1,000 pure author words of a fixed lexicon capturing formulaic appreciative and flattering expressions (such as ``thank you very much for this insightful/valuable/constructive/thoughtful comment'', ``we sincerely/deeply/greatly appreciate'', ``valuable/insightful/constructive feedback/comment/suggestion'', ``enhance the clarity/rigor/robustness/quality'' and ``greatly improved/enhanced our manuscript''; Supplementary Note~4). Event-study regressions (Fig.~5a) interact regional indicators with verified OpenAlex publication-year indicators (reference year 2022, reference region US) alongside primary-field fixed effects ($n = 48,271$); Western-institution diaspora difference-in-differences models (Fig.~5b) compare 2024--2025 against the 2017--2022 pre-ChatGPT baseline within 607 Western universities ($n = 24,615$) with institution and field fixed effects and institution-clustered standard errors. Two-tier forest regressions (Fig.~5d) standardize both detector scores and outcomes across the 2024--2025 sample while controlling for field, year, prestige and criticism severity. To rule out mechanical detector--lexicon leakage, we verified both six-year pre-ChatGPT human-era placebos (2017--2022, $n = 20,367$) and strictly disjoint cross-segment regressions linking opening-300-word praise to body-chunk AI scores ($n = 20,081$) and post-1,050-word body praise to opening-chunk AI scores ($n = 18,975$; Supplementary Table~7).

\clearpage
\noindent \textbf{Competing interests.} The authors declare no competing interests.\\

\noindent \textbf{Data and code availability.} Open peer-review records are publicly available from \emph{Nature Communications} (\url{https://www.nature.com/ncomms}). Bibliometric, institutional, citation and career-mobility metadata are publicly available via OpenAlex (\url{https://openalex.org}). Cross-national cultural indicators are publicly available from the Hofstede dimension data matrix (\url{https://geerthofstede.com/research-and-vsm/dimension-data-matrix/}), the GLOBE Project, the Schwartz Cultural Value Orientation dataset and the World Values Survey/European Values Study cultural map (\url{https://www.worldvaluessurvey.org/WVSContents.jsp?CMSID=Findings}). Open-weight AI-editing models (EditLens Llama-3.2-3B and RoBERTa-large) and base language models (Llama-3.2-3B and Llama-3.2-3B-Instruct) are publicly available via Hugging Face. World map country and territory boundary layers are sourced from Natural Earth (\url{https://www.naturalearthdata.com}, 1:110m Admin 0--Countries, public domain). All analysis scripts and aggregated source tables needed to reproduce the figures and statistical results will be deposited in a public repository upon publication.

\clearpage
\section*{Figures}

\begin{figure}[ht!]
  \centering
  \linespread{1.10}\selectfont
  \includegraphics[width=\textwidth,height=13.0cm,keepaspectratio]{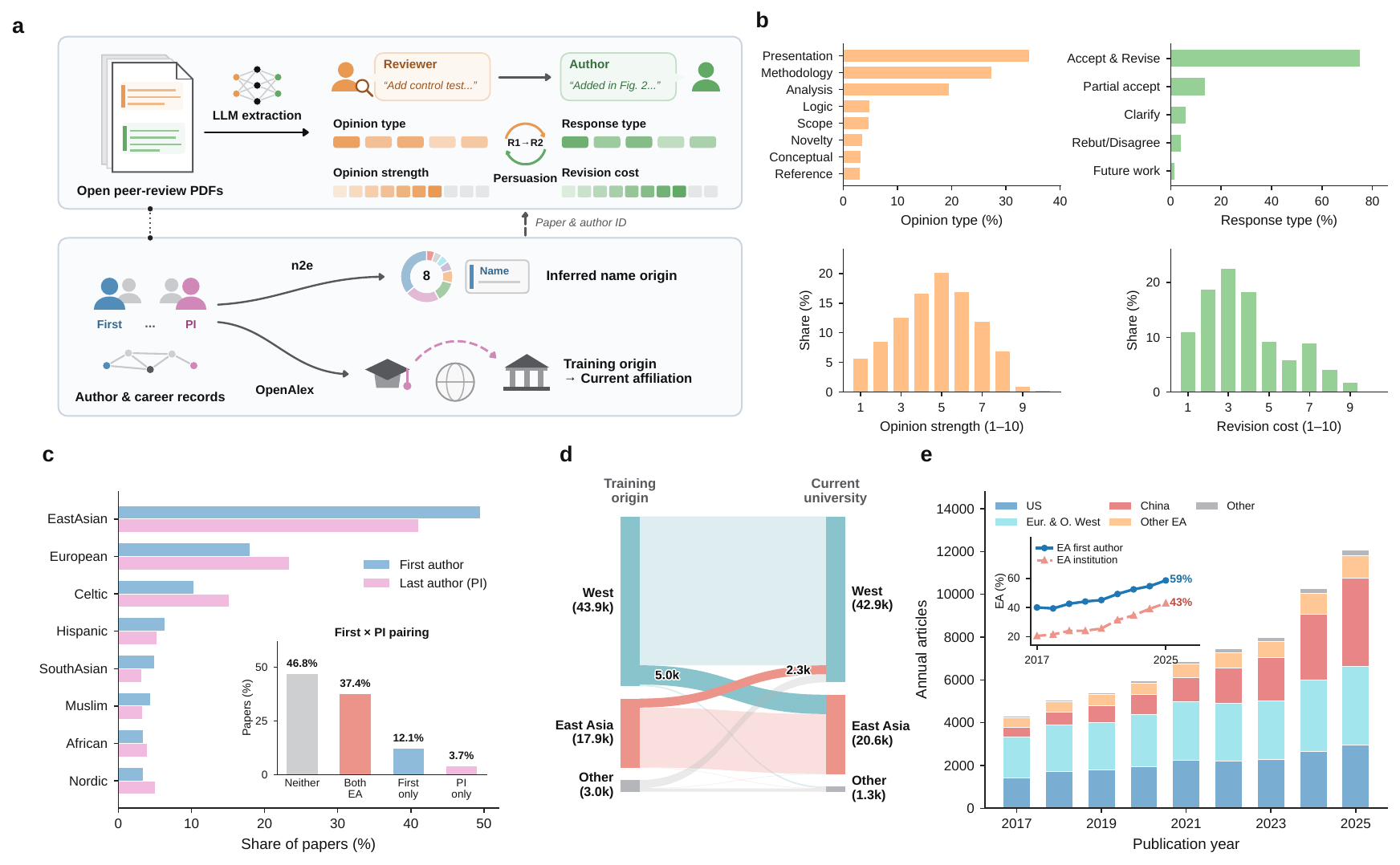}\\
  \caption{\textbf{Measurement framework, corpus structure and global demographic evolution in open peer review (2017--2025).}
  \textbf{a}, Conceptual pipeline linking 45,144 open peer-review files from \emph{Nature Communications} research articles (1,388,993 substantive comment--response exchanges, 2017--2025) strictly nested within the complete journal-wide OpenAlex bibliometric and career-origin universe of all 65,474 research articles (97,784 unique first and last authors across 3,059 last-author institutions). Reviewer-side metrics (opinion type and 1--10 opinion strength) are shown in orange; author-side metrics (five response strategies, 1--10 revision cost and persuasion outcome) are shown in green.
  \textbf{b}, Distribution of reviewer opinion strength (mean $4.77$, s.d.~$1.93$) and author revision cost (mean $3.80$, s.d.~$2.03$), together with overall shares of the eight substantive criticism types and five author response strategies across all 1,388,993 exchanges.
  \textbf{c}, Name-origin demographics of first and last authors inferred by the eight-group \texttt{n2e} neural classifier across all 65,474 \emph{Nature Communications} articles (2017--2025); inset shows lead-author pairing shares (Neither East Asian 46.8\%, Both East Asian 37.4\%, First East Asian only 12.1\%, Last author East Asian only (labelled PI EA) 3.7\%).
  \textbf{d}, Alluvial career-mobility flows connecting each last author's earliest geolocated affiliation region in OpenAlex (left) to their institutional region on the focal article (right), highlighting cross-regional circulation between East Asia and the West (2,317 East-Asia-origin articles at Western universities and 4,984 West-origin articles at East Asian universities).
  \textbf{e}, Temporal shift from 2017 to 2025 across all 65,474 articles in regional institutional shares (China rising from 10.5\% to 34.2\%; total East Asia from 20.5\% to 43.1\%) and East Asian name shares (first authors 40.1\% to 58.6\%, last authors 30.5\% to 51.4\%; top), alongside concurrent peer-review trends in Accept \& Revise rate (70.1\% to 75.8\%), revision cost (3.80 to 4.05) and rebuttal rate (5.4\% to 3.5\%; bottom).}\label{fig1}
\end{figure}

\clearpage
\begin{figure}[p]
  \centering
  \linespread{1.10}\selectfont
  \includegraphics[width=\textwidth,height=15.0cm,keepaspectratio]{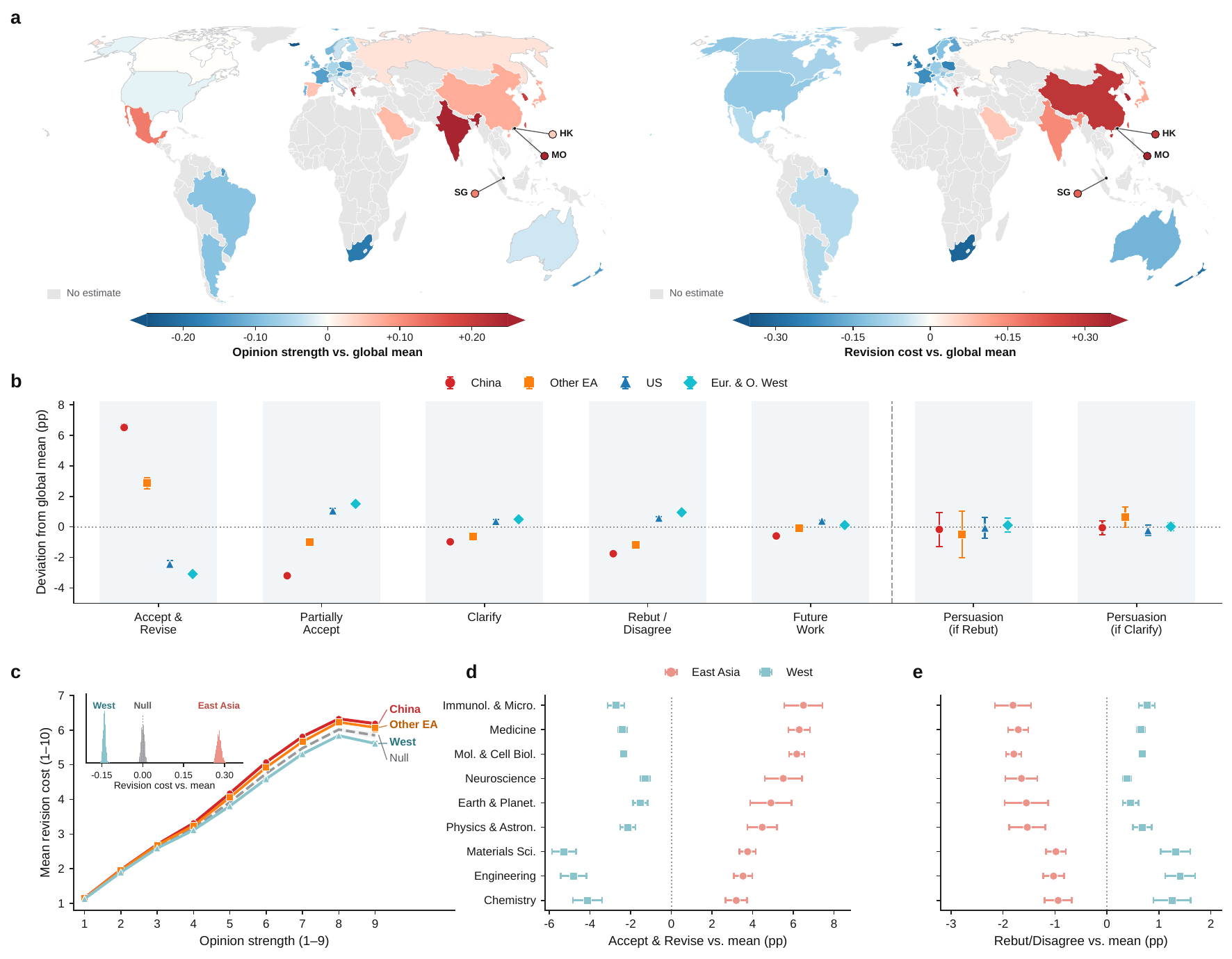}\\
  \caption{\textbf{A global cultural fault line in peer-review severity, response strategies and discipline-level universality (2017--2025).}
  \textbf{a}, Global-mean-centred (Global Mean $= 0$) Equal Earth world maps of covariate-adjusted reviewer opinion strength (left) and author revision cost (right) across all 41 economies with at least 20 articles ($n = 44,401$ covariate-complete articles, controlling for field-by-year fixed effects, author and institutional $h$-index and team size; grey indicates unestimated economies with $n < 20$; exact 95\% CI strips for the 25 economies with $n \ge 100$ are shown in Supplementary Fig.~2). Base map boundaries are sourced from Natural Earth (1:110m Admin 0--Countries, public domain).
  \textbf{b}, Comment-level deviations from the sample-weighted global mean across five response strategies ($n = 1,370,147$ exchanges in 45,115 articles) and conditional persuasion rates following explicit rebuttals ($n = 56,903$) and clarifications ($n = 81,181$), controlling for exact criticism-type by integer-severity by review-round fixed effects, field-by-year fixed effects, author and institutional prestige and team size. Points show OLS estimates and error bars show 95\% CIs clustered by article (where invisible, CIs are smaller than marker symbols). For example, mainland Chinese authors choose Accept \& Revise $+6.51$~pp above the global mean whereas US authors sit $-2.43$~pp below, a China--US gap of $+8.93$~pp, yet conditional persuasion rates after rebuttals show no regional disadvantage (China--US $-0.10$~pp, $P = 0.894$).
  \textbf{c}, Mean reported revision cost across integer opinion strength levels 1--9 ($n = 1,384,780$ comments across 45,112 articles) for China, other East Asia, the West and the 1,000-iteration permutation null (dashed grey curve with 95\% null band; error bars denote mean $\pm 1.96$ s.e.m.). Inset compares 1,000-bootstrap distributions for the West ($-0.142$, own-size null $Z = -47.1$), permutation null ($0.000$) and East Asia ($+0.279$, $Z = +48.6$).
  \textbf{d},\textbf{e}, Separate comment-level regressions in each of the nine largest OpenAlex disciplines for Accept \& Revise (\textbf{d}) and Rebut/Disagree (\textbf{e}), centred at the global mean; error bars indicate paper-clustered 95\% CIs.}\label{fig2}
\end{figure}

\clearpage
\begin{figure}[p]
  \centering
  \linespread{1.10}\selectfont
  \includegraphics[width=\textwidth,height=15.0cm,keepaspectratio]{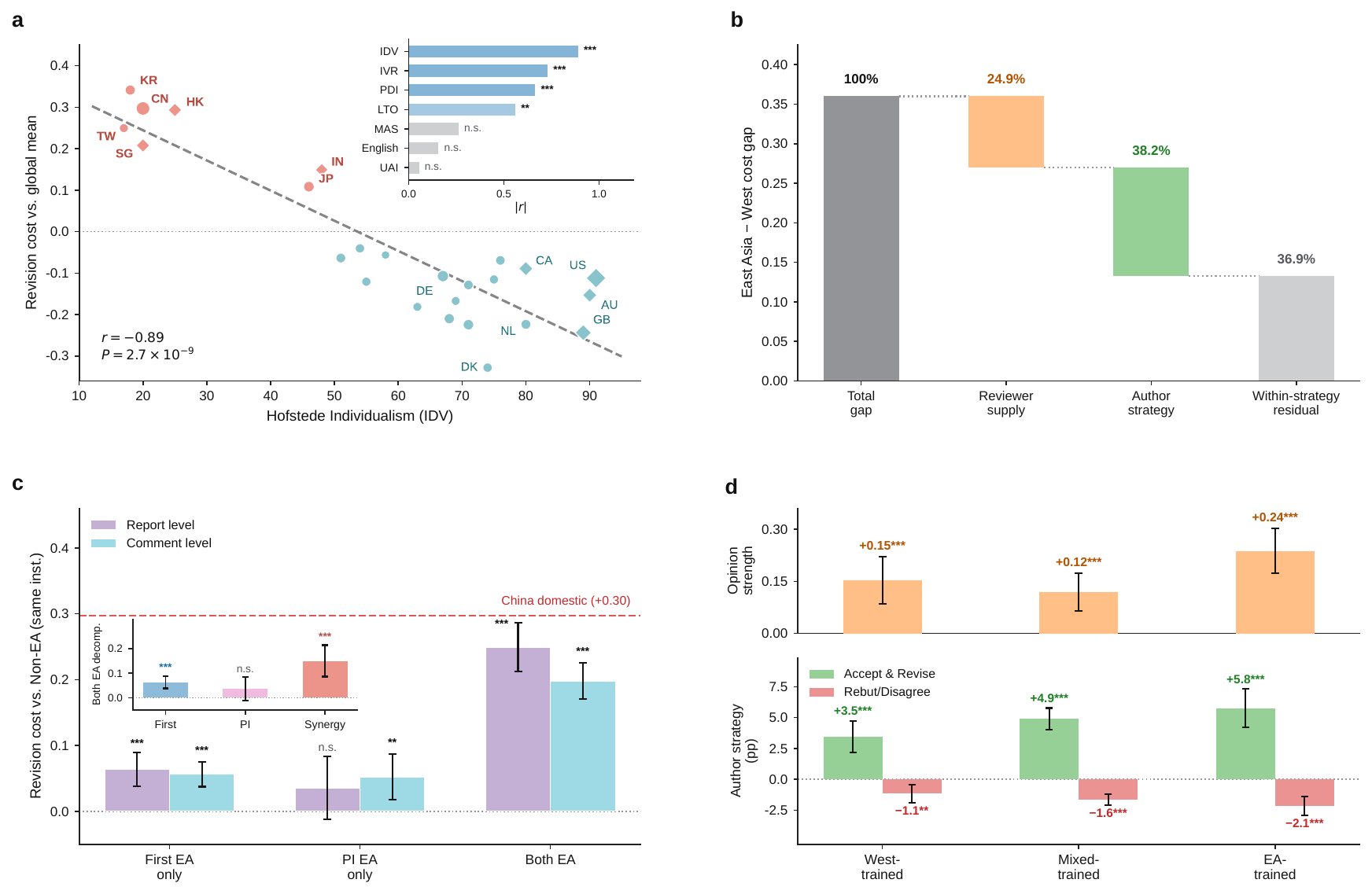}\\
  \caption{\textbf{Cultural norms, supply--demand decomposition, within-institution team synergy and career socialization.}
  \textbf{a}, Cross-national association between Hofstede individualism (IDV) and covariate-adjusted revision cost across 25 major scientific economies ($n = 43,636$ articles; two-sided Pearson $r = -0.890$, $P = 2.7 \times 10^{-9}$; diamonds denote economies where English is an official language). Inset shows $|r|$ for all six Hofstede dimensions and official English status (two-sided Pearson tests; *$P < 0.05$, **$P < 0.01$, ***$P < 0.001$; full scatter plots and cross-framework triangulation are in Supplementary Figs.~3--5).
  \textbf{b}, Decomposition of the baseline East Asia--West revision-cost gap ($+0.360$ points across $n = 1,340,556$ comments) showing both sequential adjustment (controlling first for observable reviewer supply leaves 75.1\% of the gap; adding author response strategy leaves 36.9\%) and the order-invariant Shapley--Owen attribution (36.5\% reviewer supply, 26.6\% author response strategy, 36.9\% within-strategy revision intensity).
  \textbf{c}, Name-origin team pairing inside 628 Western institutions (institution, narrow OpenAlex subfield and year fixed effects; $n = 26,734$ papers at the report level and $n = 817,521$ comments with type-by-severity fixed effects at the comment level), decomposing the Both-East-Asian-name gap ($+0.249$ at the report level) into First-EA-only ($+0.063$), Last-author-EA-only (labelled PI EA only; $+0.036$) and the super-additive shared-origin synergy interaction ($+0.150$, institution-clustered $P = 5.4 \times 10^{-6}$, representing 60.3\% of the total effect). Error bars show 95\% CIs clustered by institution (report level) or article (comment level).
  \textbf{d}, Separation of name background from OpenAlex academic career origin across 23,005 Western-institution articles (controlling for opinion strength and institution fixed effects), comparing Both-East-Asian-name teams whose lead authors began publishing in the West, in mixed regions or in East Asia against non-East-Asian teams at the same universities (top, reviewer opinion strength; bottom, Accept \& Revise and Rebut/Disagree in pp; error bars denote 95\% CIs; two-sided tests, *$P < 0.05$, **$P < 0.01$, ***$P < 0.001$).}\label{fig3}
\end{figure}

\clearpage
\begin{figure}[p]
  \centering
  \linespread{1.10}\selectfont
  \includegraphics[width=\textwidth,height=15.0cm,keepaspectratio]{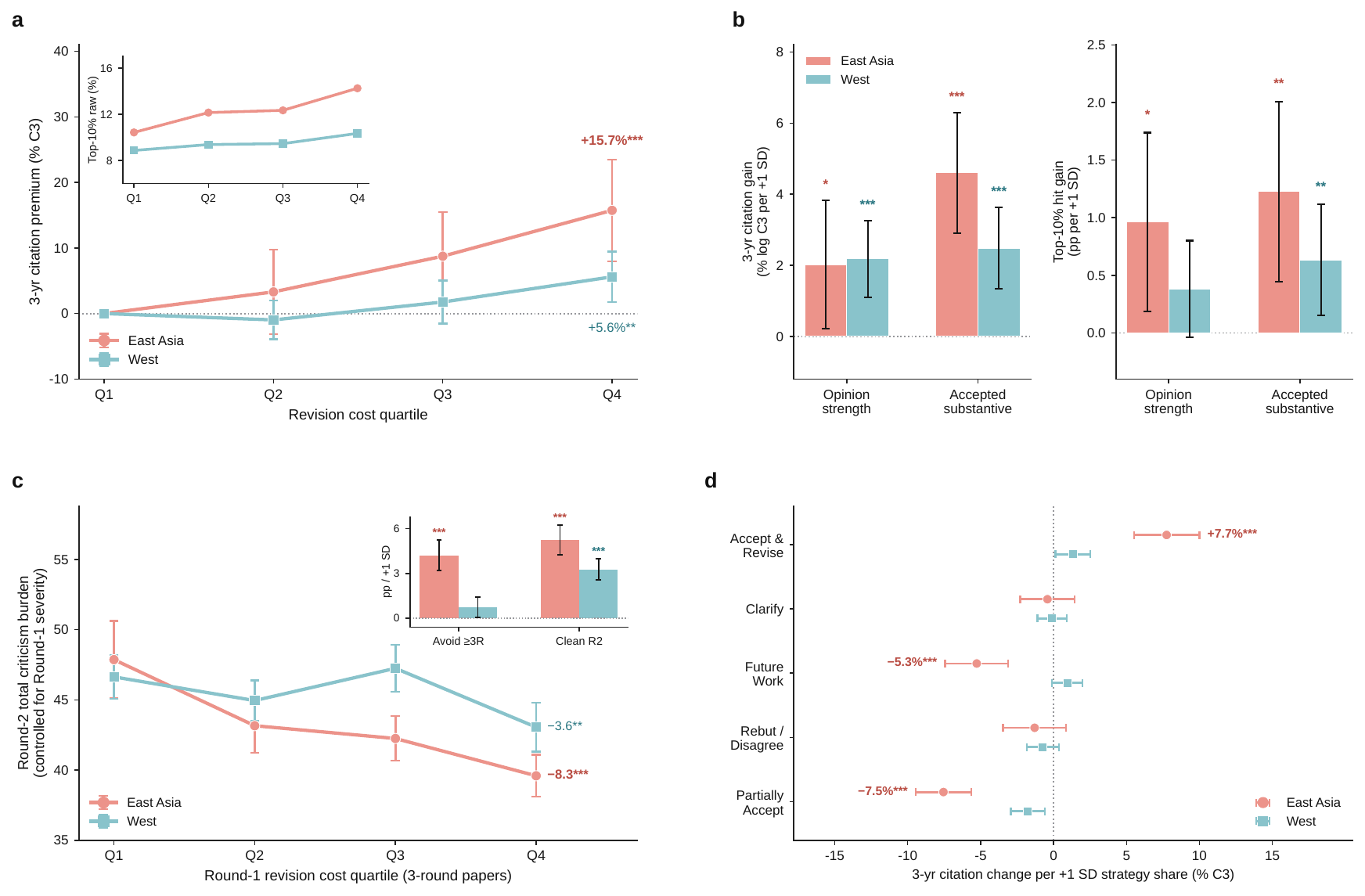}\\
  \caption{\textbf{The compliance dividend in post-publication citations and second-round peer-review burden.}
  \textbf{a}, Covariate-adjusted three-year geometric mean citation change ($\exp(b) - 1$ from $\log(1 + C_3)$ regressions, relative to Q1) across global revision-cost quartiles (Q1--Q4) within the complete OpenAlex 2017--2023 citation window ($n = 26,168$; East Asia $n = 7,359$, West $n = 18,809$), controlling for opinion strength, author and institutional $h$-index, team size and field-by-year fixed effects. East Asian Q4 papers exhibit a $+15.7$\% citation premium ($P = 1.9 \times 10^{-5}$) versus $+5.6$\% in the West ($P = 0.004$; continuous interaction $P = 0.001$). Inset shows unadjusted raw shares of top-10\% field-by-year cited papers across quartiles (East Asia 10.4\% to 14.2\% versus West 8.9\% to 10.3\%; adjusted pooled continuous interaction $+0.85$~pp per s.d., $P = 0.056$).
  \textbf{b}, Progressive upstream-to-downstream comparison estimating standardized mean opinion strength and standardized accepted substantive criticism count (excluding presentation and reference comments) in separate controlled regressions (controlling for author and institutional $h$-index, team size and field-by-year fixed effects to avoid mediator overcontrol) for three-year citations (left, \% $\log(1 + C_3)$ per $+1$ s.d.) and field-by-year top-10\% hit probability (right, pp per $+1$ s.d.).
  \textbf{c}, Non-terminal Round-2 total criticism burden (summed opinion strength) across first-round revision-cost quartiles in strictly three-round manuscripts (2017--2025, $n = 10,849$, controlling for first-round severity, comment count and field-by-year fixed effects): East Asian burden drops by $-8.27$ points (47.9 to 39.6, $P = 4.3 \times 10^{-7}$), 2.3 times the Western drop ($-3.58$, difference-in-differences $P = 0.013$). Inset shows unconditional full-sample ($n = 41,141$, all manuscripts with $\ge 2$ rounds) per-$+1$ s.d. gains in avoiding $\ge 3$ rounds and achieving a clean Round-2 acceptance.
  \textbf{d}, Standardized five-strategy forest plot showing three-year citation changes (\% $C_3$ per $+1$ s.d. share of each response strategy; $n = 26,168$). East Asian papers show a $+7.7$\% premium for Accept \& Revise ($P = 2.3 \times 10^{-12}$) alongside negative associations for Partially Accept ($-7.5$\%, $P = 7.2 \times 10^{-14}$) and Promise for Future Work ($-5.3$\%, $P = 3.5 \times 10^{-6}$), roughly four- to fivefold steeper than Western slopes (interaction $P < 10^{-6}$). Throughout all panels, error bars show HC1 95\% CIs; two-sided tests, *$P < 0.05$, **$P < 0.01$, ***$P < 0.001$.}\label{fig4}
\end{figure}

\clearpage
\begin{figure}[p]
  \centering
  \linespread{1.10}\selectfont
  \includegraphics[width=\textwidth,height=15.0cm,keepaspectratio]{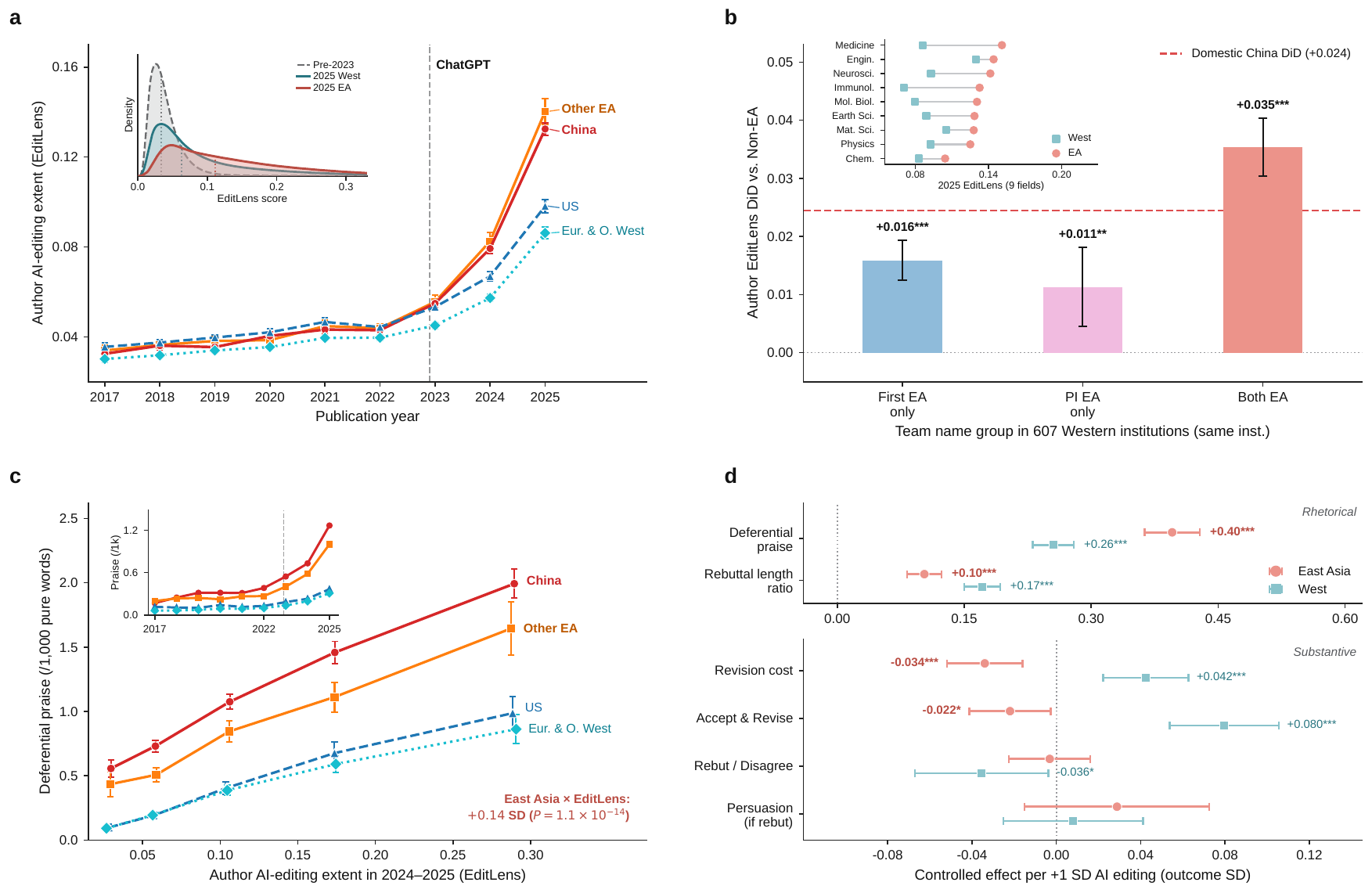}\\
  \caption{\textbf{Generative AI amplifies deferential peer-review rhetoric in East Asia while decoupling from substantive revision (2017--2025).}
  \textbf{a}, Annual mean author AI-editing extent (EditLens Llama-3.2-3B, 0--1 scale) across the four core regions from 2017 to 2025 ($n = 47,242$ verified research articles; error bars show 95\% CIs). Inset compares log-space kernel density estimates of author EditLens scores across the six-year pre-ChatGPT baseline (2017--2022, $n = 20,615$, median $0.034$) with 2025 Western ($n = 6,142$, median $0.063$) and 2025 East Asian ($n = 4,993$, median $0.112$) distributions (vertical dotted lines mark medians).
  \textbf{b}, Same-institution difference-in-differences estimates of post-2023 author EditLens surges (2024--2025 versus 2017--2022) across team name pairings within 607 Western universities ($n = 24,615$ articles, institution and field fixed effects): Both-EA-name teams rise by $+0.035$ ($P = 1.7 \times 10^{-44}$, exceeding the dashed domestic China 2024--2025 benchmark of $+0.024$), compared with $+0.016$ for First-EA-only ($P = 5.5 \times 10^{-18}$) and $+0.011$ for Last-author-EA-only (labelled PI EA only; $P = 0.002$; borderline synergy contrast $+0.008$, institution-clustered $P = 0.065$). Inset shows 2025 mean author EditLens scores across all nine major OpenAlex disciplines (East Asia exceeds the West in 9 out of 9 fields).
  \textbf{c}, Controlled 2024--2025 dose--response relationship between author AI-editing extent (five bins) and deferential praise expressions per 1,000 pure author words ($n = 20,081$ articles; East Asia $\times$ EditLens interaction $+0.145$ s.d., $P = 1.1 \times 10^{-14}$). Inset tracks annual regional deferential praise trajectories from 2017 to 2025.
  \textbf{d}, Two-tier standardized forest plot of controlled outcome changes per $+1$ s.d. of author EditLens in 2024--2025 (rhetorical tier: $n = 8,641$ East Asian and $n = 11,440$ Western articles; substantive tier: $n = 7,321$ East Asian and $n = 9,813$ Western articles on comment-level metrics; persuasion conditional on rebuttal: $n = 2,712$ and $n = 5,573$). Error bars denote 95\% CIs; cross-detector replication with EditLens RoBERTa-large and unsupervised Fast-DetectGPT is presented in Supplementary Fig.~6; two-sided tests, *$P < 0.05$, **$P < 0.01$, ***$P < 0.001$.}\label{fig5}
\end{figure}

\end{document}